\documentclass[aps,pre,reprint,onecolumn,notitlepage,10pt,showkeys,amsmath,amssymb,longbibliography,nofootinbib]{revtex4-2}
\usepackage{graphicx,booktabs}
\usepackage[T1]{fontenc}
\usepackage{xcolor}
\newcommand{\rev}[1]{#1}
\newcommand{\newrev}[1]{#1}
\newcommand{\latestrev}[1]{#1}
\newcommand{\av}[1]{\left\langle #1\right\rangle}

\newcommand{\Prob}{\operatorname{Prob}}
\newcommand{\PP}{\xrightarrow{\mathrm P}}
\newcommand{\PD}{\xrightarrow{\mathrm d}}
\renewcommand{\theequation}{\thesection.\arabic{equation}}
\makeatletter\@addtoreset{equation}{section}\makeatother
\begin{document}
\title{Sparsity and Robustness in Deterministic Small-World Networks with Generation-Dependent Branching}
\author{Tohru Tashiro}
\affiliation{Comprehensive Education Center, Aichi University of Technology, 50-2 Manori, Nishihasama-cho, Gamagori, Aichi 443-0047, Japan}
\author{Norikazu Suzuki}
\affiliation{College of Science and Technology, Nihon University, Chiba 274-8501, Japan}
\begin{abstract}
We introduce a deterministic network obtained by connecting all ancestor--descendant pairs in a rooted tree whose branching factor is halved from one generation to the next. As the depth $m$ of the underlying tree tends to infinity, the mean shortest-path length approaches 2 and the mean local clustering coefficient approaches 1. The total number of links $E_m$ is asymptotic to $N_m\sqrt{2\log_2N_m}$, where $N_m$ is the number of vertices. Thus, the growth in the number of links is substantially reduced relative to the ancestor closure of a binary tree with fixed branching (Binary closure), while retaining the same limiting structural properties. For the proposed model, we show analytically that the fraction of vertices in the largest connected component converges in probability to unity for any fixed link retention probability $p>0$ and that the mean robustness $\av{R_m}$ against random link removal also converges to unity. For both models, the mean robustness approaches unity as $1-\av{R_m}\sim N_m/E_m$. When the expected number of retained links per vertex, $c=pE_m/N_m$, is held fixed, the fraction of vertices in the largest connected component converges in probability to $1-e^{-c}$ in both models, despite their different branching rules. By contrast, in Mandala A, which combines three instances of Binary closure, the limiting ensemble average of this fraction is smaller than that of the proposed model at the same $c$: \rev{T}he proposed model achieves the same limiting mean fraction of vertices in the largest connected component with a smaller expected number of retained links per vertex than Mandala A. Furthermore, because $1-\av{R_m}\sim(41/36)N_m/E_m$ for Mandala A, the proposed model requires asymptotically about 12.2\% fewer initial links per vertex to achieve the same high mean robustness.
\end{abstract}
\maketitle
\section{Introduction}
In systems comprising many interacting elements, such as communication, transportation, and neural networks, the pattern of connections plays a central role in understanding the properties of the system as a whole. Two standard measures of network structure are the mean shortest-path length between vertices and the clustering coefficient. The former measures the average number of links along the shortest paths between vertices, whereas the latter quantifies the extent to which neighboring vertices are connected to one another. Watts and Strogatz \cite{ref1} showed that the high clustering characteristic of regular networks can coexist with the short path lengths characteristic of random networks. \newrev{They referred to networks exhibiting these two properties as small-world networks.} This finding provided a starting point for understanding the interplay between global and local network structure.

Short path lengths and high clustering are not, however, the only considerations in network construction. Since establishing and maintaining connections in real networks entails a cost, it is also important to achieve desirable structural properties with as few connections as possible. Latora and Marchiori \cite{ref2,ref3} introduced measures of global and local communication efficiency and developed a framework for economic small-world networks that also accounts for connection costs. Their framework highlights the importance of assessing both structural performance and the connections required to achieve it.

\newrev{Naturally, the statistical properties of a network are closely related to its connectivity pattern. One approach to examining this relationship is} to study deterministic networks with explicit construction rules. Dorogovtsev et al. \cite{ref4}, for example, introduced a network generated by a simple recursive rule and analyzed its degree and shortest-path-length distributions. In such models, the construction rules can be used to investigate the mechanisms underlying structural properties. Comparing networks with different construction rules can further reveal the role of individual rules in determining these properties.

\newrev{Here we consider undirected, unweighted networks with equal link costs to clarify how network construction rules affect both structural properties and connection cost. This assumption allows us to focus on the effects of network construction rules without introducing additional factors such as the physical length or weight of individual links. We adopt} the mean shortest-path length and the mean local clustering coefficient as measures of structural properties and the number of links as a measure of connection cost.

\newrev{\rev{Let us take the ancestor closure of a perfect binary tree (hereafter referred to as \textit{Binary closure}) as a reference. As we show in Sec.~III C, the depth of the underlying tree grows in proportion to $\log_2N_m$ as $m\to\infty$.} Since every vertex is connected to all its ancestors, the total number of links is asymptotic to $N_m\log_2N_m$. Thus, although the link density vanishes, the number of links per vertex grows with network size. Consider changing the branching rule of the rooted tree while retaining the connections to ancestors. Increasing the branching factor near the root may allow a comparable number of vertices to be accommodated in a shallower tree, thereby reducing the number of links to ancestors. We therefore examine whether the growth in the number of links can be reduced relative to fixed binary branching while preserving a short mean shortest-path length and a high mean local clustering coefficient\rev{, that is, while preserving the small-world properties}.}

\newrev{The Mandala Network \cite{ref5}, which is based on the same ancestor--descendant connections as Binary closure, provides another reference for our study.} It is constructed from rooted trees growing from several central vertices, by adding links to ancestors and connecting all vertices in each generation to form a single cycle. In the Mandala Network, the mean shortest-path length converges to a finite value and the link density tends to zero as the network grows. The spectral properties and consensus dynamics of hierarchical small-world networks connecting ancestors and descendants in perfect multiway trees have also been studied recently \cite{ref6}. A common feature of these networks is that links to ancestors provide short paths between vertices in different generations.

Reducing connection costs would, however, be of limited benefit if it substantially compromised network robustness. Studies of network robustness have used percolation theory and related approaches to analyze changes in connectivity caused by the loss of vertices or links. Callaway et al. \cite{ref7} analyzed site and bond percolation on random graphs with general degree distributions. Paul et al. \cite{ref8} studied the optimization of robustness against random failures and targeted removal under a fixed connection cost, as measured by the mean degree. Schneider et al. \cite{ref9} and Zeng and Liu \cite{ref10} assessed network robustness not only in terms of the threshold for loss of connectivity but also in terms of the size of the largest connected component throughout the removal process. Whereas the original study of the Mandala Network focused primarily on robustness against vertex removal, we consider random link removal to examine how reducing the number of links affects the size of the largest connected component after failures. In particular, we investigate how well connectivity is preserved when the growth in the number of links is reduced and what quantitative relationship exists between robustness and connection cost.

\rev{The paper is organized as follows. In Sec.~II, we introduce a deterministic network based on a rooted tree with large branching factors near the root that decrease by a factor of two from one generation to the next toward the leaves, connecting all ancestor--descendant pairs. We also introduce two comparison networks, Binary closure and Mandala A. In Sec.~III, we show that this construction preserves the limiting values of 2 and 1 for the mean shortest-path length and the mean local clustering coefficient, respectively, while requiring asymptotically fewer links per vertex than Binary closure at comparable network sizes. In Sec.~IV, we analyze connectivity under random link removal and derive a common limiting curve for the proposed network and Binary closure in terms of the expected number of retained links per vertex. We also establish an asymptotic relationship between connection cost and mean robustness. In Sec.~V, we compare the proposed model with Mandala A and show that the proposed model requires a smaller expected number of retained links per vertex to attain the same limiting mean fraction of vertices in the largest connected component. We also quantify the difference in connection cost for a given level of mean robustness. In Sec.~VI, we discuss the results and present our conclusions.}

\section{Network construction}
\subsection{Proposed network}
Figure 1 illustrates the construction of the proposed network. First, we construct a rooted tree whose branching factor is largest at the root and is halved at each successive generation, as shown in Fig.~1(a). In addition to parent--child links, we then introduce links between ancestors and descendants that are not adjacent in the tree. Figure 1(b) illustrates the proposed network obtained in this way.
\begin{figure}[htbp]\centering
\includegraphics[width=.93\linewidth]{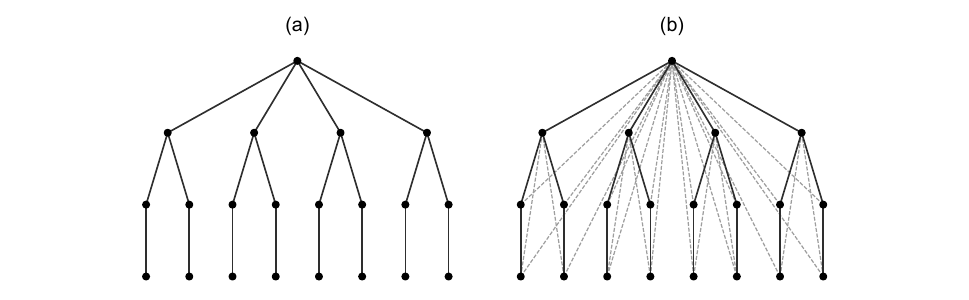}
\caption{Construction of the proposed network for $m=3$. (a) Rooted tree with successive branching factors of 4, 2, and 1. (b) Proposed network in which all ancestor--descendant pairs are connected. Solid lines indicate parent--child links, and dashed lines indicate the additional ancestor--descendant links.}
\end{figure}
Consider a rooted tree of depth $m$, where $m$ is a nonnegative integer and the deepest generation is generation $m$. The root is assigned to generation 0, and each vertex in generation $\ell$ is given
\begin{equation}b_m(\ell)=2^{m-\ell-1},\qquad 0\leq\ell<m\end{equation}
children. We connect every pair of vertices in this rooted tree by a link if one is an ancestor of the other. The resulting simple undirected graphs form a family of quasi-threshold graphs \cite{ref11}.

\subsection{Comparison networks}
To clarify the role of the construction rules of the proposed network in determining its structural properties and robustness, we introduce two comparison networks.
The first comparison network is Binary closure, constructed by connecting all ancestor--descendant pairs in a perfect binary tree, in which every internal vertex has two children and all leaves are at the same depth. Since Binary closure and the proposed network share the same rule for connecting ancestors and descendants, \rev{the comparison of the two networks} allows us to examine the effects of their different branching rules.
The second network \rev{used for comparison} is Mandala Network A \rev{\cite{ref5}}. We refer to the set of vertices comprising one root and all its descendants as a \newrev{\textit{community}}. Here we construct three instances of Binary closure and, in each generation, connect the vertices within each community in a chain and join the communities by one link between each pair, forming a single cycle containing all vertices of that generation. The three roots in generation 0 are connected to one another. In the original definition of Mandala A, the three roots constitute generation 1; here we assign them to generation 0 to use the same generation numbering for all models.

\section{Structural properties and connection cost}
\rev{Hereafter,} $N_m$ \rev{and} $E_m$ denote the numbers of vertices and links, respectively, in each model at depth $m$. In this section, we derive the limiting structural properties and asymptotic relations as $m\to\infty$.
\subsection{Numbers of vertices and links}
The number of vertices in generation $\ell$ is
\begin{equation}n_m(\ell)=2^{\ell(2m-\ell-1)/2}.\end{equation}
Each vertex is connected to all its ancestors, so \newrev{that} each vertex in generation $\ell$ has $\ell$ links to its ancestors. Hence, the total numbers of vertices and links are
\begin{equation}N_m=\sum_{\ell=0}^m n_m(\ell),\qquad E_m=\sum_{\ell=0}^m\ell n_m(\ell),\end{equation}
respectively. Writing the remaining depth as $s=m-\ell$ and defining
\begin{equation}S_m=\sum_{s=0}^m 2^{-s(s-1)/2},\qquad \mu_m=\frac{1}{S_m}\sum_{s=0}^m s2^{-s(s-1)/2},\end{equation}
we obtain
\begin{equation}N_m=2^{m(m-1)/2}S_m,\qquad E_m=N_m(m-\mu_m).\end{equation}
Since both $S_m$ and $\mu_m$ converge to finite values as $m\to\infty$, we have
\begin{equation}\frac{E_m}{N_m}\sim m\sim\sqrt{2\log_2 N_m}.\end{equation}
Both the tree depth and the number of links per vertex grow as the square root of the logarithm of the network size, which is slower than the logarithmic growth in Binary closure and Mandala A, as discussed in Sec.~III C.
\subsection{Mean shortest-path length and mean local clustering coefficient}
In the proposed network, the root is adjacent to every other vertex. The shortest-path length between any two vertices is therefore at most 2. There are $E_m$ adjacent vertex pairs, and the distance between every other pair is 2. Consequently, the mean shortest-path length $L_m$ satisfies, as $m\to\infty$,
\begin{equation}L_m=2-\frac{2E_m}{N_m(N_m-1)}\longrightarrow 2.\end{equation}

We next calculate the mean local clustering coefficient. The local clustering coefficient is the fraction of pairs of neighbors that are adjacent to each other and is defined to be zero for vertices of degree less than 2. A vertex in generation $\ell=m-s$ has $m-s$ ancestors and $N_s-1$ descendants. Its degree is therefore
\begin{equation}k=m-s+N_s-1.\end{equation}
All ancestors of a given vertex are adjacent to one another, and each ancestor is adjacent to every descendant of that vertex. Thus, nonadjacent pairs among its neighbors can occur only among its descendants. Using this property, we obtain the mean local clustering coefficient for $m\geq2$ as
\begin{equation}\overline C_m=1-\frac{1}{S_m}\sum_{s=2}^{m}\frac{2^{-s(s-1)/2}\{N_s(N_s-1)-2E_s\}}{(m-s+N_s-1)(m-s+N_s-2)}.\end{equation}
For fixed $s$, each term tends to zero as $m\to\infty$. Since $\sum_{s=0}^\infty 2^{-s(s-1)/2}$ converges, it follows that $\lim_{m\to\infty}\overline C_m=1$.
In particular, for vertices in the last two generations, every pair of neighbors is adjacent. These vertices account for approximately 75.7\% of all vertices in the large-network limit. The high mean local clustering coefficient of the proposed network thus arises from the complete graphs formed by sets of ancestors and the concentration of vertices near the leaves. These structural properties are shown in Figs.~2(a) and 2(b).
\subsection{Comparative analysis of sparsity}
For Binary closure, the total numbers of vertices and links are given by
\begin{equation}N_m=2^{m+1}-1,\qquad E_m=(m-1)2^{m+1}+2.\end{equation}
For Mandala A, the three copies of Binary closure and the additional cycles within each generation give
\begin{equation}N_m=3(2^{m+1}-1),\qquad E_m=3(m2^{m+1}+1).\end{equation}
For Binary closure, the limiting values of the mean shortest-path length and the mean local clustering coefficient can be obtained by the same arguments as in Sec.~III B. The mean shortest-path length of Mandala A was derived analytically in Ref.~\cite{ref5}. Furthermore, the additional cycles increase the degree of each vertex by only two, whereas the minimum degree of Binary closure diverges as $m\to\infty$. Their effect on the local clustering coefficient therefore vanishes in this limit. Including the results for the proposed model obtained in Sec.~III B, we have, as $m\to\infty$,
\begin{equation*}L_m\longrightarrow\begin{cases}2&\text{\rev{(}Proposed model, Binary closure\rev{)}},\\8/3&\text{\rev{(}Mandala A\rev{)}},\end{cases}\end{equation*}
and
\begin{equation*}\overline C_m\longrightarrow1\qquad\text{(all three models)}.\end{equation*}
These results demonstrate that the proposed model exhibits \rev{the same small-world properties as Binary closure and Mandala A, namely, short path lengths and high local clustering.} Figures 2(a) and 2(b) show how the mean shortest-path length and the mean local clustering coefficient approach their respective limiting values with increasing network size.

Although the link density $2E_m/[N_m(N_m-1)]$ vanishes in all three models, the number of links per vertex diverges \rev{at different rates}. From Eqs.~(III.5), (III.9), and (III.10), we obtain, as $m\to\infty$,
\begin{equation*}\frac{E_m}{N_m}\sim m\sim\begin{cases}\sqrt{2\log_2N_m}&\text{\rev{(}Proposed model\rev{)}},\\\log_2N_m&\text{\rev{(}Binary closure, Mandala A\rev{)}}.\end{cases}\end{equation*}
This difference in the growth rates is clearly reflected in Fig.~2(c). For example, the proposed network with 86,561 vertices has 439,328 links, whereas Mandala A with 98,301 vertices has 1,376,259 links.

\begin{figure}[htbp]\centering\includegraphics[width=\linewidth]{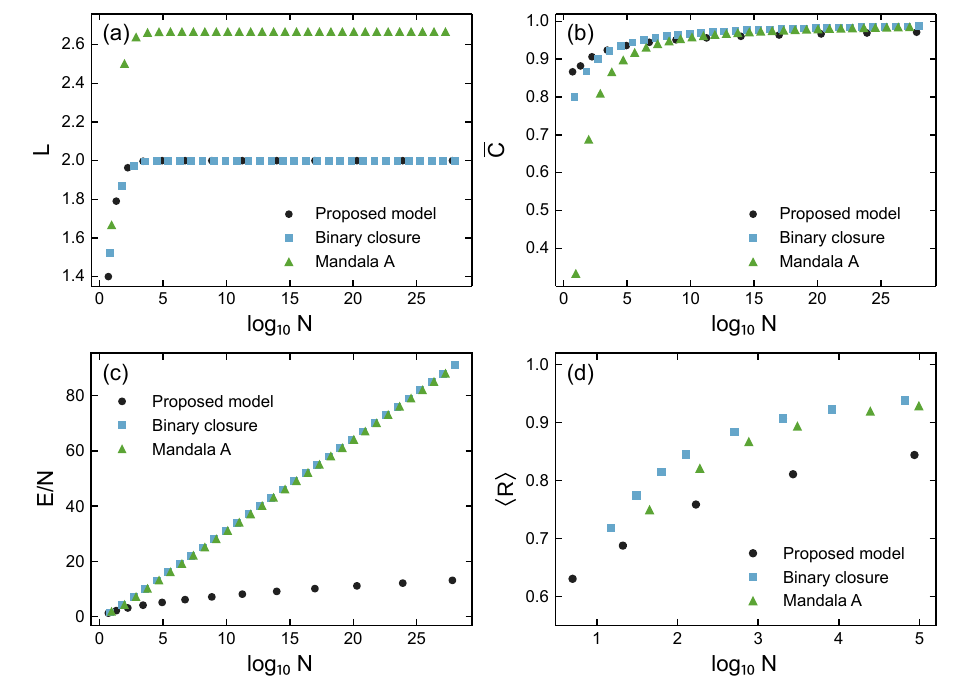}
\caption{\rev{Dependence of structural properties and mean robustness on the number of vertices.} (a) Mean shortest-path length, (b) mean local clustering coefficient, and (c) number of links per vertex, calculated from exact expressions. (d) Mean robustness against random sequential link removal (80--400 trials per point; standard errors are indistinguishable from the markers on this scale). \rev{The subscript $m$ is omitted from the axis labels.}}
\end{figure}
By adopting a generation-dependent branching rule, we have substantially reduced the growth in the number of links per vertex relative to both comparison models, while retaining the short paths and high local clustering that characterize them. This result demonstrates the potential of branching rules as a means of controlling connection cost without sacrificing \rev{small-world properties} in the large-network limit.

\section{Robustness against random link removal}
\subsection{Measures of robustness}
In this section, we investigate how the reduction in the number of links achieved by the generation-dependent branching rule affects network robustness against random link removal. Each link is independently retained with probability $p$. Let $M_m(p)$ be the number of vertices in the largest connected component formed by the retained links. We define the fraction of vertices belonging to this component, relative to the original network size, as $X_m(p)=M_m(p)/N_m$.

To assess robustness over the entire link removal process, we also apply the link-robustness index of Zeng and Liu \cite{ref10} to random sequential link removal. Let $M_m^{\mathrm{seq}}(Q)$ denote the number of vertices in the largest connected component immediately after $Q$ links have been removed. The robustness index is then defined as
\begin{equation}R_m=\frac{1}{E_m}\sum_{Q=1}^{E_m}\frac{M_m^{\mathrm{seq}}(Q)}{N_m}.\end{equation}
The removal order is chosen uniformly at random. In numerical calculations with $T$ trials, the averages are estimated as
\begin{equation*}\av{R_m}\simeq\frac{1}{T}\sum_{i=1}^{T}R_m^{(i)},\qquad\av{X_m(p)}\simeq\frac{1}{T}\sum_{i=1}^{T}X_m^{(i)}(p),\end{equation*}
where $\av{\cdot}$ denotes an ensemble average and the superscript $(i)$ denotes the value in the $i$th trial. The sequential removal process can also be simulated by adding links in the reverse order of removal and recording the number of vertices in the largest connected component \cite{ref13}.

The two ensemble averages are related by the exact identity
\begin{equation}1-\av{R_m}=\frac{E_m+1}{E_m}\int_0^1[1-\av{X_m(p)}] \,dp.\label{eq:relation}\end{equation}
To derive this identity, let $f_{m,j}$ denote the ensemble average of the fraction of vertices in the largest connected component when $j$ links are chosen uniformly at random and retained. Setting $Q=E_m-j$ in the sequential link removal process gives
\begin{equation*}f_{m,j}=\av{\frac{M_m^{\mathrm{seq}}(E_m-j)}{N_m}}.\end{equation*}
Taking the ensemble average of Eq.~(IV.1) thus yields $\av{R_m}=E_m^{-1}\sum_{j=0}^{E_m-1}f_{m,j}$. When each link is independently retained with probability $p$, the probability that $j$ links remain is $\binom{E_m}{j}p^j(1-p)^{E_m-j}$, and the mean fraction of vertices in the largest connected component conditional on $j$ retained links is $f_{m,j}$. Summing these conditional averages weighted by their corresponding probabilities gives \cite{ref13}
\begin{equation*}\av{X_m(p)}=\sum_{j=0}^{E_m}\binom{E_m}{j}p^j(1-p)^{E_m-j}f_{m,j}.\end{equation*}
The integral of each binomial probability over $0\leq p\leq1$ is $1/(E_m+1)$. Since $f_{m,E_m}=1$ when all links are retained,
\begin{equation*}\int_0^1\av{X_m(p)}\,dp=\frac{1}{E_m+1}\sum_{j=0}^{E_m}f_{m,j}=\frac{E_m\av{R_m}+1}{E_m+1}.\end{equation*}

\subsection{Retained links and the largest connected component}
To compare networks with different initial numbers of links, we use the expected number of retained links per vertex,
\begin{equation}c=p\frac{E_m}{N_m}.\end{equation}
For fixed $c>0$, as $m\to\infty$, the proposed model and Binary closure both satisfy (\rev{see} Appendix A)
\begin{equation}X_m\left(\frac{cN_m}{E_m}\right)\PP1-e^{-c},\end{equation}
where $\PP$ denotes convergence in probability. Since $0\leq X_m(p)\leq1$, the ensemble average converges to the same value. Defining $F_{\mathrm P}(c),F_{\mathrm B}(c)$ as the limits of the ensemble-averaged fractions of vertices in the largest connected component for the proposed model and Binary closure, respectively, we obtain
\begin{equation}F_{\mathrm P}(c)=F_{\mathrm B}(c)=\lim_{m\to\infty}\av{X_m\left(\frac{cN_m}{E_m}\right)}=1-e^{-c},\end{equation}
where the limit is taken separately for each model. For example, if the expected number of retained links is three times the number of vertices, the fraction of vertices in the largest connected component converges in probability to $1-e^{-3}\simeq0.9502$ in both models.

\subsection{Mean robustness}
For the proposed model and Binary closure, the following convergence holds for any fixed retention probability $p>0$ (see Appendix A).
\begin{equation}X_m(p)\PP1.\end{equation}
Thus, for any fixed removal fraction less than 100\%, almost all vertices belong to a single connected component in the large-network limit. In contrast, if all links are removed, $X_m(0)=1/N_m\to0$.

Changing variables to $c=pE_m/N_m$ in Eq.~(IV.2) gives
\begin{equation*}\frac{E_m}{N_m}(1-\av{R_m})=\frac{E_m+1}{E_m}\int_0^{E_m/N_m}\left[1-\av{X_m\left(\frac{cN_m}{E_m}\right)}\right]dc.\end{equation*}
Using Eq.~(IV.5) and taking $m\to\infty$ (see Appendix \rev{C} for the interchange of limit and integration), we obtain for both models
\begin{equation*}\lim_{m\to\infty}\frac{E_m}{N_m}(1-\av{R_m})=\int_0^\infty[1-F_{\mathrm P}(c)]\,dc=\int_0^\infty e^{-c}\,dc=1,\end{equation*}
where we have used $F_{\mathrm B}(c)=F_{\mathrm P}(c)=1-e^{-c}$. Hence, using Eqs.~(III.5) and (III.9), we obtain, as $m\to\infty$,
\begin{equation}1-\av{R_m}\sim\frac{N_m}{E_m}\sim\begin{cases}\displaystyle\frac{1}{\sqrt{2\log_2N_m}}&\text{\rev{(}Proposed model\rev{)}},\\[5pt]\displaystyle\frac{1}{\log_2N_m}&\text{\rev{(}Binary closure\rev{)}},\end{cases}\end{equation}
which implies that the mean robustness converges to unity for both models, but more slowly for the proposed model with fewer links at comparable network sizes.

Figure 2(d) illustrates the increase in mean robustness with network size. The slower convergence for the proposed model predicted by Eq.~(IV.7) is also reflected in the numerical results. For example, the mean robustness is 0.8441 for the proposed model ($N_m=86{,}561$), 0.9378 for Binary closure ($N_m=65{,}535$), and 0.9282 for Mandala A ($N_m=98{,}301$).

\section{Comparison with Mandala A}
\subsection{Retained links and the largest connected component}
In the proposed model and Binary closure, a large connected component forms around a single root even after random link removal. By contrast, in Mandala A, a large connected component forms within each of the three communities. Therefore, the number of vertices in the largest connected component of the entire network after link removal depends on how many of these three components are connected to one another. As described in Sec.~II B, a given pair of communities is connected by one link in each generation, for a total of $m+1$ links. For fixed $c>0$, Eq.~(III.10) gives $p=cN_m/E_m\sim c/m$ as $m\to\infty$, so that the probability that at least one of these links is retained satisfies
\begin{equation*}1-(1-p)^{m+1}\longrightarrow1-e^{-c}.\end{equation*}
As shown in Appendix B, the events that at least one intercommunity link in the upper generations is retained are independent for the three pairs of communities, and the probability of each event converges to $1-e^{-c}$ in the large-network limit. Let $H$ be a random variable with the limiting distribution of the maximum number of roots belonging to the same connected component after link removal. For fixed $c>0$, in the limit $m\to\infty$, we obtain
\begin{equation}X_m\left(\frac{cN_m}{E_m}\right)\PD (1-e^{-c})\frac{H}{3},\end{equation}
where $\PD$ denotes convergence in distribution. The random variable $H$ takes the values 1, 2, or 3, and its distribution is derived in Appendix B. Therefore, with $F_{\mathrm M}(c)$ defined as the limit of the ensemble-averaged fraction of vertices in the largest connected component for Mandala A, Equation (V.1) gives
\begin{align}F_{\mathrm M}(c)&=\lim_{m\to\infty}\av{X_m\left(\frac{cN_m}{E_m}\right)}\notag\\&=(1-e^{-c})\frac{\av H}{3}\notag\\&=(1-e^{-c})\left(1-e^{-2c}+\frac13e^{-3c}\right).\end{align}

For every $c>0$,
\begin{equation}F_{\mathrm P}(c)=F_{\mathrm B}(c)>F_{\mathrm M}(c),\end{equation}
which is also evident in Fig.~3.

Thus, the proposed model requires a smaller expected number of retained links per vertex than Mandala A to attain the same limiting mean fraction of vertices in the largest connected component. This difference arises because, in Mandala A, even if connectivity within each community is preserved, the loss of intercommunity links can disconnect the components containing the respective roots from one another.
\begin{figure}[htbp]\centering\includegraphics[width=.54\linewidth]{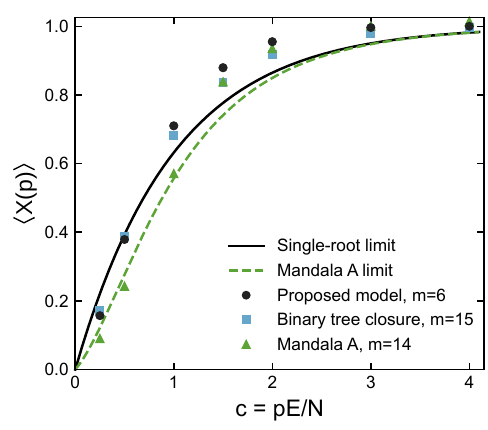}
\caption{Ensemble-averaged fraction of vertices in the largest connected component (each data point averaged over 100 numerical trials) as a function of the expected number of retained links per vertex, $c=pE_m/N_m$. The solid black line represents $F_{\mathrm P}(c)=F_{\mathrm B}(c)$, and the dashed green line represents $F_{\mathrm M}(c)$. \latestrev{Standard errors are indistinguishable from the markers on this scale.} \rev{The subscript $m$ is omitted from the axis labels.}}
\end{figure}
\subsection{Comparison of mean robustness}
Applying the same change of variables as in Sec.~IV C to Eq.~(IV.2) and using Eq.~(V.2), we obtain for Mandala A as $m\to\infty$ (see Appendix \rev{C} for the interchange of limit and integration)
\begin{align*}\lim_{m\to\infty}\frac{E_m}{N_m}(1-\av{R_m})&=\int_0^\infty[1-F_{\mathrm M}(c)]\,dc\\&=\int_0^\infty\left(e^{-c}+e^{-2c}-\frac43e^{-3c}+\frac13e^{-4c}\right)dc\\&=\frac{41}{36},
\end{align*}
yielding
\begin{equation}1-\av{R_m}\sim\frac{41}{36}\frac{N_m}{E_m}.\end{equation}

Together with the results in Sec.~IV, the mean robustness of the three models in the large-network limit can be expressed as
\begin{equation}\av{R_m}\simeq\begin{cases}
\displaystyle 1-\frac{N_m}{E_m}&\text{\rev{(}Proposed model, Binary closure\rev{)}},\\[5pt]
\displaystyle 1-\frac{41}{36}\frac{N_m}{E_m}&\text{\rev{(}Mandala A\rev{)}}.
\end{cases}\end{equation}
Here $\simeq$ denotes an asymptotic approximation in terms of the difference from unity. These results reveal that, when the initial numbers of links per vertex $E_m/N_m$ are asymptotically equal, the proposed model has higher mean robustness than Mandala A. To achieve the same high mean robustness (asymptotically equal differences from unity), the ratio of the required values of $E_m/N_m$ approaches $36/41$. The proposed model therefore requires asymptotically about 12.2\% fewer initial links per vertex than Mandala A for the same level of mean robustness.

\section{Discussion and conclusions}
We have introduced a deterministic network with larger branching factors in generations closer to the root and with links between all ancestor--descendant pairs. \rev{The proposed model exhibits small-world properties:} As $m\to\infty$, the mean shortest-path length approaches 2, and the mean local clustering coefficient approaches 1. We have shown that, relative to Binary closure, the growth in the total number of links can be reduced from $N_m\log_2N_m$ to $N_m\sqrt{2\log_2N_m}$ while preserving the same limiting values of these quantities.

Despite the reduced growth in the number of links, the mean robustness of the proposed model against random link removal converges to unity. Convergence is slower than for Binary closure, but in both models the difference from unity is asymptotic to $N_m/E_m$. Although the proposed model and Binary closure differ substantially in their branching rules and network growth rates, the fraction of vertices in the largest connected component after random link removal follows the same limiting function $1-e^{-c}$ when expressed in terms of the expected number of retained links per vertex $c$. In contrast, Mandala A, in which three instances of Binary closure are joined by links between vertices in the same generation, yields a limiting function that is strictly smaller than those of the proposed model and Binary closure for all $c>0$. These results show that differences in branching rules and differences in intercommunity connectivity play distinct roles in determining connectivity after random link removal.

Compared with Mandala A, the proposed model requires a smaller expected number of retained links per vertex to attain the same limiting mean fraction of vertices in the largest connected component: \rev{I}t requires asymptotically about 12.2\% fewer initial links per vertex to attain the same high mean robustness. This difference arises because the loss of intercommunity links in Mandala A can disconnect the components containing the respective roots, whereas in the proposed model the numerous ancestor--descendant links preserve paths to the root.

\begin{acknowledgments}
We would like to thank members of the astrophysics laboratory at Ochanomizu University for extensive discussions.
\end{acknowledgments}

\par
\appendix
\renewcommand{\theequation}{\thesection.\arabic{equation}}
\renewcommand{\thesection}{\Alph{section}}
\section{Derivation of Eqs. (IV.4) and (IV.6)}
For the proposed model and Binary closure, we derive upper and lower bounds on the number of vertices in the largest connected component and show that they have the same limit after normalization. We first fix $c>0$ and set $p=cN_m/E_m$.

We designate generations 0 through $h-1$ as the \textit{upper generations} and generations $h$ through $m$ as the \textit{lower generations}. For sufficiently large $m$, we set $r=\lceil\sqrt m\rceil$ and $h=m-r$. Let $U_m$ denote the total number of upper-generation vertices. The numbers of vertices in successive generations in the two models give
\begin{equation}\frac{U_m}{N_m}=\frac{\sum_{\ell=0}^{h-1}n_m(\ell)}{N_m}\leq\frac{hn_m(h-1)}{n_m(m)}\leq m2^{-(m-h)}\to0\qquad(m\to\infty).\tag{A.1}\end{equation}

An upper-generation vertex $v_i$ other than the root is connected to the root by paths through its descendants as well as by a direct link. A path through a single descendant requires two links, both of which are retained with probability $p^2$. Since two-link paths through different descendants do not share any links, if $v_i$ has $D_i$ descendants, the probability that it is disconnected from the root is at most $(1-p^2)^{D_i}$. Note that other paths to the root, including the direct link, may still survive. Each upper-generation vertex other than the root has at least $2^{m-h}$ descendants. Let $\varepsilon_m(p)$ denote the probability that at least one upper-generation vertex is disconnected from the root. Thus, using $U_m<N_m$, we obtain
\begin{align}\varepsilon_m(p)&\leq U_m(1-p^2)^{2^{m-h}}\notag\\&\leq N_m(1-p^2)^{2^{m-h}}\notag\\&\leq N_m e^{-p^2 2^{m-h}}.\tag{A.2}\end{align}
Since $p\sim c/m$ and $\log N_m=O(m^2)$, $\varepsilon_m(p)$ converges to zero as $m\to\infty$. Thus, the probability that all upper-generation vertices are connected to the root converges to unity.

Let $Y_m$ be the number of lower-generation vertices that retain at least one direct link to an upper-generation ancestor, and let $Z_m$ be the number of retained links with both endpoints in the lower generations. If all upper-generation vertices are connected to the root, the largest connected component contains at least $U_m+Y_m$ vertices. Consider connecting additional lower-generation vertices, one at a time, to the component containing the $U_m+Y_m$ vertices through retained links within the lower generations. At most $Z_m$ vertices can be added to this component in this way, and hence
\begin{equation}U_m+Y_m\leq N_mX_m(p)\leq U_m+Y_m+Z_m.\tag{A.3}\end{equation}

Each lower-generation vertex has $h$ ancestors in the upper generations. Since the links from distinct lower-generation vertices to their upper-generation ancestors do not overlap, $Y_m$ follows a binomial distribution with $N_m-U_m$ trials and success probability $1-(1-p)^h$. By the law of large numbers and Eq.~(A.1), as $m\to\infty$,
\begin{equation}\frac{Y_m}{N_m}=\frac{Y_m}{N_m-U_m}\left(1-\frac{U_m}{N_m}\right)\PP1-e^{-c}.\tag{A.4}\end{equation}

Before link removal, a vertex in generation $\ell$ ($h\leq\ell\leq m$) has $\ell-h$ links to ancestors within the lower generations, and this number is at most $m-h$. Counting each link within the lower generations once, at its descendant endpoint, gives the following bound on the total number of such links before removal:
\begin{align*}\sum_{\ell=h}^m(\ell-h)n_m(\ell)&\leq(m-h)\sum_{\ell=h}^m n_m(\ell)\\&=(m-h)(N_m-U_m)\leq(m-h)N_m.
\end{align*}
Since each link is independently retained with probability $p$, $Z_m$ follows a binomial distribution with $\sum_{\ell=h}^m(\ell-h)n_m(\ell)$ trials and success probability $p$. Thus, using $p\sim c/m$ and $m-h=\lceil\sqrt m\rceil$, we obtain
\begin{equation*}\frac{\av{Z_m}}{N_m}=\frac{p}{N_m}\sum_{\ell=h}^m(\ell-h)n_m(\ell)\leq p(m-h)\to0\qquad(m\to\infty).\end{equation*}
For any $\varepsilon>0$, Markov's inequality gives
\begin{equation*}0\leq\Prob\left(\frac{Z_m}{N_m}\geq\varepsilon\right)\leq\frac{\av{Z_m}}{\varepsilon N_m}\to0\qquad(m\to\infty),\end{equation*}
and hence
\begin{equation}\frac{Z_m}{N_m}\PP0\qquad(m\to\infty).\tag{A.5}\end{equation}

Dividing Eq.~(A.3) by $N_m$ yields
\begin{equation*}\frac{U_m+Y_m}{N_m}\leq X_m(p)\leq\frac{U_m+Y_m+Z_m}{N_m}.\end{equation*}
Since this inequality holds whenever all upper-generation vertices are connected to the root, it follows from Eq.~(A.2) that the inequality holds with probability tending to unity as $m\to\infty$. Therefore, by combining the equations (A.1), (A.4), and (A.5), we obtain, as $m\to\infty$,
\begin{equation*}X_m\left(\frac{cN_m}{E_m}\right)\PP1-e^{-c},\end{equation*}
which is Eq.~(IV.4).

Finally, we consider the case of a fixed retention probability $p>0$. Equation (A.2) again gives $\varepsilon_m(p)\to0$ as $m\to\infty$. Since $1-(1-p)^h\to1$, the same argument as in Eq.~(A.4) yields
\begin{equation*}\frac{Y_m}{N_m}\PP1.\end{equation*}
Consequently, the lower bound in Eq.~(A.3), together with $X_m(p)\leq1$, yields
\begin{equation*}X_m(p)\PP1,\end{equation*}
which is Eq.~(IV.6).

\section{Limiting fraction of vertices in the largest connected component of Mandala A}
We derive Eqs.~(V.1) and (V.2) for Mandala A. Throughout this appendix, we fix $c>0$ and set $p=cN_m/E_m$, which is asymptotic to $c/m$ as $m\to\infty$ according to Eq.~(III.10). We use the same parameters $r$ and $h$ defining the boundary between generations as in Appendix A.

For each community of Mandala A, the arguments leading to Eqs.~(A.1), (A.2), and (A.4) remain valid. The only modification concerns the estimate leading to Eq.~(A.5).

In Mandala A, all vertices in each generation are connected in a cycle spanning the three communities. Each vertex has at most two of these links to other vertices in the same community. Since each such link is counted at both endpoints, their total number within each community is at most $N_m/3$. Thus, the upper bound on the expected number of retained links within the lower generations, $\av{Z_m}$, derived in Appendix A increases by at most $pN_m/3$. Since $p\to0$, this additional term divided by the number of vertices in the community, $N_m/3$, also tends to zero.

Consequently, the results of Eqs.~(A.1), (A.4), and (A.5) hold for each community, with $N_m$ replaced by $N_m/3$.

Let $S_{m,i}$ denote the number of vertices in the component containing the root \latestrev{within the $i$th community}. Following the argument leading to Eq.~(A.3), we obtain
\begin{equation*}\frac{S_{m,i}}{N_m}=\frac13\frac{S_{m,i}}{N_m/3}\PP\frac{1-e^{-c}}{3}\qquad(m\to\infty).\end{equation*}
For each pair of communities, there is one intercommunity link in each upper generation, including the link directly connecting their roots in generation 0. The probability that all $h$ of these links are removed is $(1-p)^h$. Hence, the probability that at least one is retained is
\begin{equation*}q_m=1-(1-p)^h\longrightarrow1-e^{-c}\qquad(m\to\infty).\end{equation*}
The lower generations contain a total of $3(r+1)$ intercommunity links. By Bernoulli's inequality, the probability that at least one of these links is retained satisfies
\begin{equation*}1-(1-p)^{3(r+1)}\leq3(r+1)p\longrightarrow0\qquad(m\to\infty).\end{equation*}
Combining the result corresponding to Eq.~(A.2) with the above estimate, we find that all upper-generation vertices in each community are connected to their respective roots and no intercommunity links are retained in the lower generations, with probability tending to unity as $m\to\infty$. Consequently, the connectivity among the three communities is determined entirely by the retention of intercommunity links in the upper generations.

Let $H_m$ denote the maximum number of roots belonging to the same connected component after link removal. From the above results, the distribution of $H_m$ is asymptotically equivalent to that obtained for a triangle whose three links are independently retained with probability $q_m$.

Since $q_m\to1-e^{-c}$, $H_m$ converges in distribution to a random variable $H$ with probability distribution
\begin{align*}\Prob(H=1)&=e^{-3c},\\\Prob(H=2)&=3(1-e^{-c})e^{-2c},\\\Prob(H=3)&=1-3e^{-2c}+2e^{-3c}.\end{align*}
Consequently,
\begin{align*}\frac{\av H}{3}&=\frac13\left[e^{-3c}+6(1-e^{-c})e^{-2c}+3(1-3e^{-2c}+2e^{-3c})\right]\\&=1-e^{-2c}+\frac13e^{-3c}.\end{align*}
The fraction of vertices in the largest connected component, $X_m$, therefore satisfies
\begin{equation*}X_m\left(\frac{cN_m}{E_m}\right)-\frac{1-e^{-c}}{3}H_m\PP0\qquad(m\to\infty).\end{equation*}
Since $H_m\PD H$, we obtain
\begin{equation*}X_m\left(\frac{cN_m}{E_m}\right)\PD(1-e^{-c})\frac{H}{3}\qquad(m\to\infty),\end{equation*}
which is Eq.~(V.1). Since $0\leq X_m(p)\leq1$, convergence in distribution implies convergence of the expectation, yielding
\begin{align*}F_{\mathrm M}(c)&=\lim_{m\to\infty}\av{X_m\left(\frac{cN_m}{E_m}\right)}\\&=(1-e^{-c})\frac{\av H}{3}\\&=(1-e^{-c})\left(1-e^{-2c}+\frac13e^{-3c}\right),\end{align*}
which is Eq.~(V.2).

\renewcommand{\thesection}{\rev{\Alph{section}}}
\section{Interchange of limit and integration}
In this appendix, we set $p=cN_m/E_m$ and use the same parameters $r$ and $h$ defining the boundary between generations as in Appendix A.

First, we show that the limit and integration in the derivation of Eq.~(IV.7) can be interchanged for the proposed model and Binary closure. The lower bound in Eq.~(A.3) gives, with probability at least $1-\varepsilon_m(p)$,
\begin{equation*}1-X_m(p)-\frac{N_m-U_m-Y_m}{N_m}\leq0.\end{equation*}
Otherwise, the left-hand side is at most 1, since
\begin{equation*}1-X_m(p)-\frac{N_m-U_m-Y_m}{N_m}=\frac{U_m+Y_m}{N_m}-X_m(p)\leq1,\end{equation*}
where we have used $U_m+Y_m\leq N_m$ and $X_m(p)\geq0$. Taking the ensemble average, we obtain
\begin{equation*}1-\av{X_m(p)}-\frac{N_m-U_m-\av{Y_m}}{N_m}\leq0\cdot[1-\varepsilon_m(p)]+1\cdot\varepsilon_m(p)=\varepsilon_m(p).\end{equation*}
Thus,
\begin{align*}1-\av{X_m(p)}&\leq\frac{N_m-U_m-\av{Y_m}}{N_m}+\varepsilon_m(p)\\&=\frac{N_m-U_m}{N_m}(1-p)^h+\varepsilon_m(p)\\&\leq(1-p)^h+\varepsilon_m(p).\end{align*}
The equality follows from the fact that $Y_m$ follows a binomial distribution with $N_m-U_m$ trials and success probability $1-(1-p)^h$.

We now derive an upper bound independent of $m$ for each term on the right-hand side. For the first term, since $hN_m/E_m\to1$ as $m\to\infty$, we have, for sufficiently large $m$,
\begin{equation*}(1-p)^h\leq e^{-ph}=e^{-chN_m/E_m}\leq e^{-c/2}.\end{equation*}
For the second term, since $N_m/E_m\sim1/m$, $m-h=\lceil\sqrt m\rceil$, and $\log N_m=O(m^2)$, we have, for sufficiently large $m$,
\begin{equation*}\left(\frac{N_m}{E_m}\right)^2 2^{m-h}\geq\log N_m+1.\end{equation*}
Thus, for $c\geq1$, Eq.~(A.2) gives
\begin{align*}\varepsilon_m(p)&\leq N_m e^{-p^2 2^{m-h}}\\&=\exp\left[\log N_m-c^2\left(\frac{N_m}{E_m}\right)^2 2^{m-h}\right]\\&\leq\exp\left[(1-c^2)\log N_m-c^2\right]\\&\leq e^{-c^2}\leq e^{-c}.\end{align*}
Combining these estimates, for $c\geq1$ we obtain
\begin{equation*}0\leq1-\av{X_m(p)}\leq e^{-c/2}+e^{-c}\leq2e^{-c/2}.\end{equation*}
For $0\leq c<1$, we also have $0\leq1-\av{X_m(p)}\leq1\leq2e^{-c/2}$. Extending the integrand by zero for $c>E_m/N_m$, we obtain an integrable upper bound $2e^{-c/2}$ independent of $m$. The dominated convergence theorem therefore justifies the interchange of limit and integration in the derivation of Eq.~(IV.7).

For Mandala A, the probability that the upper-generation vertices belong to more than one connected component is at most $N_m e^{-p^2 2^{m-h}}+3(1-p)^h$, as follows from Eq.~(A.2) and the intercommunity link probabilities derived in Appendix B. By the same argument as above, we obtain
\begin{align*}0\leq1-\av{X_m(p)}&\leq4(1-p)^h+N_m e^{-p^2 2^{m-h}}\\&\leq4e^{-c/2}+e^{-c}\\&\leq5e^{-c/2}\end{align*}
for $c\geq1$ and sufficiently large $m$. As above, we set the integrand to zero for $c>E_m/N_m$. Thus, $5e^{-c/2}$ is an integrable upper bound independent of $m$ for all $c\geq0$. The interchange of limit and integration in the derivation of Eq.~(V.4) is thus justified in the same way.

\end{document}